\documentclass{aa}
\usepackage{natbib}
\bibpunct{(}{)}{;}{a}{}{,} %
\usepackage{graphicx}
\usepackage{txfonts}
\usepackage{amsmath}
\usepackage{xcolor}
\usepackage[colorlinks=true,linkcolor=blue,urlcolor=blue,citecolor=blue]{hyperref}
\usepackage{orcidlink}
\AtBeginDocument{\nolinenumbers}\let\linenumbers\nolinenumbers

\newcommand{\feh}{\ensuremath{[\mathrm{Fe/H}]}}
\newcommand{\kms}{\ensuremath{\,\mathrm{km\,s^{-1}}}}
\newcommand{\kpc}{\ensuremath{\,\mathrm{kpc}}}
\newcommand{\kpckms}{\ensuremath{\,\mathrm{kpc\,km\,s^{-1}}}}
\newcommand{\Msun}{\ensuremath{\,\mathrm{M_\odot}}}
\newcommand{\rapo}{\ensuremath{r_\mathrm{apo}}}
\newcommand{\rperi}{\ensuremath{r_\mathrm{peri}}}
\newcommand{\Lz}{\ensuremath{L_z}}

\newcommand{\vz}{\ensuremath{v_z}}
\newcommand{\vR}{\ensuremath{v_R}}
\newcommand{\vphi}{\ensuremath{v_\phi}}

\begin{document}

\title{Sita: an unmixed, very metal-poor polar stream crossing the solar neighbourhood}
\titlerunning{Sita: an unmixed polar stream near the Sun}

\author{Anirudh Shankar\orcidlink{0009-0008-7455-1880}\inst{1}
        \and Wassim Tenachi\orcidlink{0000-0001-8392-3836}\inst{1,2,3}
        \and Rodrigo Ibata\orcidlink{0000-0002-3292-9709}\inst{1}
        \and Salvatore Ferrone\orcidlink{0000-0003-1623-6643}\inst{1}
        \and Zhen Yuan\orcidlink{0000-0002-8129-5415}\inst{4,5}
        \and Nicolas Martin\orcidlink{0000-0002-1349-202X}\inst{1,6}
        }
\authorrunning{A. Shankar et al.}

\institute{Universit\'e de Strasbourg, CNRS, Observatoire astronomique de Strasbourg, UMR 7550, F-67000 Strasbourg, France\\
           \email{anirudh.shankar@astro.unistra.fr}
           \and Ciela -- Montreal Institute for Astrophysical Data Analysis and Machine Learning
           \and Mila -- Quebec Artificial Intelligence Institute
           \and School of Astronomy and Space Science, Nanjing University, Nanjing, Jiangsu 210093, China
           \and Key Laboratory of Modern Astronomy and Astrophysics, Nanjing University, Ministry of Education, Nanjing 210093, China
           \and Max-Planck-Institut f\"ur Astronomie, K\"onigstuhl 17, D-69117 Heidelberg, Germany
           }

\date{Received December 23, 2026}

\abstract
  {\textit{Gaia} DR4 more than doubles the number of halo stars near the Sun (within 3 kpc) with full phase-space coordinates,
   opening the local halo to a search for structures too sparse to detect in earlier releases. We report the
   discovery of Sita, a new polar stream identified in \textit{Gaia} DR4 through the clustering of overdensities in
   action space. It is very metal-poor, with \feh$=-2.30^{+0.06}_{-0.03}$ from Pristine-\textit{Gaia} photometric metallicities. Its detected stars lie 0.2--8.0\kpc\ from the Sun, and we identify 65 member stars, moving upward and inward through the disc. To establish the significance of this upward motion, we create mock catalogues in which the stars' directions of motion are randomised, and find that a signal this strong arises with a probability below $2\times10^{-5}$ ($>4.3\sigma$). Sita shares no star with any published group or stream, and differs in its orbits from the nearby structures DTG-67, Typhon, ED-4 and LMS-1 and from every stream of the \textit{Gaia} DR3 STREAMFINDER atlas. Its colour--magnitude
   diagram is that of a population older than $\sim12$\,Gyr. Sita is the debris of a low-mass, very metal-poor
   progenitor, either an ultra-faint dwarf galaxy or a globular cluster, seen as it passes through the solar
   neighbourhood. High-resolution spectroscopy can decide between these two scenarios.}


\maketitle

\section{Introduction}
\label{sec:intro}
The majority of the stellar halo in the solar neighbourhood was brought in by accreted galaxies \citep[e.g.][]{Helmi2020,DeasonBelokurov2024,BonacaPriceWhelan2025}.
The debris of such an accretion soon spreads over the sky, but its stars keep similar energies, angular momenta and
actions. In a static, axisymmetric potential these are integrals of motion, and the actions, being adiabatic invariants,
stay nearly constant even when the potential changes slowly compared with the orbital periods \citep{BinneyTremaine2008}.
For instance, streams in a host that doubles its mass keep their structure, with only small imprints of the growth \citep{BuistHelmi2015}.
The debris therefore remains a clump in the space of these integrals of motion long after
any spatial coherence is lost \citep{Helmi1999,HelmideZeeuw2000}. Searches in this space have recovered the debris of the
Gaia-Enceladus-Sausage merger, first seen as a population of stars on radial orbits in velocity space
\citep{Belokurov2018} and identified in energy and angular momentum by \citet{Helmi2018}, the Helmi streams
\citep{Helmi1999,Koppelman2019} and a growing list of smaller objects \citep[e.g.][]{Dodd2023, Tenachi2022, Oria2022}.

A clump in integrals of motion does not by itself say to what degree its stars have mixed. As debris ages, its stars
drift apart along their orbits until they are spread uniformly in orbital phase over the orbits they share; the debris
is then \emph{phase-mixed}, and any spatial coherence is gone. Streams are debris that is not yet phase-mixed, so
finding them requires a second criterion besides the clump. The direction of motion provides one. In a phase-mixed
population in an axisymmetric potential, a star at a given position with velocity components $(\vR, \vz)$ is just as
likely as one with $(-\vR, -\vz)$: both lie on the same orbit, with the same energy, angular momentum and actions. A
phase-mixed clump therefore holds as many stars with $(\vR, \vz)$ as with $(-\vR, -\vz)$, and a strong excess in one
direction indicates debris that has not yet mixed. This can be tested against an explicit null hypothesis.

Such a search needs full phase-space coordinates for many halo stars near the Sun. \textit{Gaia} Data Release 4 (DR4;
\citealt{GaiaDR4summary,GaiaDR4astrometry}) provides radial velocities for about 250 million sources (85 million flagged as
valid), against 34 million in DR3 \citep{Sartoretti2026}, and has already revealed new streams, satellites and the debris
of a disrupted globular cluster \citep{Shipp2026Beas,Ferguson2026,Chandra2026,Kane2026}. In this paper we search the
resulting local halo sample blindly in action space, looking for clumps whose stars move in one direction, and report
Sita\footnote{Sita, the heroine of the Ramayana, was born of the Earth; we chose the name in reference to \textit{Gaia}.},
a very metal-poor structure on polar orbits whose stars are crossing the disc upward near the Sun.

Sect.~\ref{sec:selection} describes the data and sample, Sect.~\ref{sec:finding} the clustering and how Sita was identified, and
Sect.~\ref{sec:robustsec} the significance of its one-way motion and its robustness. Sects.~\ref{sec:characteristics}--\ref{sec:outward}
present its properties, compare it with known structures and describe Sita-outward, Sect.~\ref{sec:origin} discusses its
progenitor and environment, and Sect.~\ref{sec:summary} summarises.

\section{Data and sample}
\label{sec:selection}
\label{sec:sample}

We use \textit{Gaia} DR4 stars with positions, proper motions, parallaxes and radial velocities. Parallaxes
are corrected for the zero-point bias supplied with the release, and distances are the inverse of the
corrected parallax, which is adequate for the signal-to-noise above 5 that we require. The Sun is at
$R_0 = 8.224$\kpc, 2.8\,pc above the plane, moving with $(11.1, 250.2, 7.25)$\kms; in this right-handed
frame disc stars have $\Lz < 0$\kpckms. Actions $(J_R, J_\phi, J_z)$ were computed with the St\"ackel fudge
\citep{Binney2012} in \textsc{agama} \citep{Vasiliev2019}, in the \citet{McMillan2017} potential.

The cuts are listed in Table~\ref{tab:cuts}. The radial-velocity uncertainty limit removes stars whose velocity uncertainties
would otherwise scatter them across action space. The apocentre limit removes most of the thick disc and
inner halo while keeping outer-halo debris that passes near the Sun. Stars within 12\degr\ of the LMC and 6\degr\ of the SMC are removed, because the parallaxes of bright Cloud stars remain biased after the zero-point correction \citep{Fabricius2021}; such stars can pass our parallax cut and, placed far too close, form spurious clumps in action space.  Finally we keep halo-like
kinematics,
\begin{equation}
  \left| \left(\vR,\ \vphi + v_\mathrm{c}(R),\ \vz\right) \right| > 210\kms ,
  \label{eq:halocut}
\end{equation}
where $\vR$, $\vphi$ and $\vz$ are the star's Galactocentric radial, azimuthal and vertical velocities and $v_\mathrm{c}(R)$ is
the circular speed of the potential at its cylindrical radius $R$ (232.8\kms\ at $R_0$). Because disc rotation has $\vphi<0$\kms\ in
our frame, a star on a circular disc orbit has $\vphi\approx-v_\mathrm{c}(R)$, so the left-hand side is the star's speed relative to a
circular orbit at its radius; near the Sun this reduces to the cut of \citet{Dodd2023}, made relative to the local standard of rest. The final sample has 96\,615 stars, 66\,666 of them with photometric
metallicities from the Pristine-\textit{Gaia} synthetic catalogue \citep{Martin2024}.

\begin{table}
  \centering
  \caption{Selection of the sample. Each cut is applied to the stars left by the previous ones.}
  \label{tab:cuts}
  \begin{tabular}{lr}
    \hline
    Cut & Stars left \\
    \hline
    $G \le 16$, corrected $\varpi/\sigma_\varpi > 5$, & \\
    \quad $E < 0$\,km$^2$\,s$^{-2}$, finite actions & 60\,150\,016 \\
    $\sigma_{v_\mathrm{los}} \le 5$\kms & 40\,755\,977 \\
    $\rapo > 15$\kpc & 454\,290 \\
    Magellanic Cloud masks ($12\degr$, $6\degr$) & 451\,616 \\
    Halo kinematics, Eq.~(\ref{eq:halocut}) & 96\,615 \\
    \hline
  \end{tabular}
\end{table}

\section{Finding Sita}
\label{sec:finding}

\subsection{Clustering in action space}
\label{sec:clustering}

For each star we compare the density of its neighbourhood in action space on two scales, using Gaussian
kernels of widths $h_{\text{narrow}}=(60, 60, 40)$ and $h_{\text{broad}}=(480, 480, 320)$\kpckms\ in $(J_R, J_\phi, J_z)$. The log ratio
$S_i = \ln \rho_\mathrm{narrow} - \ln \rho_\mathrm{broad}$ is high for a star in a dense clump above
the smooth background. These widths, and the other settings of the method described below, were chosen by how well they
recover known objects (Sect.~\ref{app:clustering}).

The clustering then gathers stars around the peaks of $S$; stars that fall below a floor in $S$, or whose peaks are too faint
or have too few stars, are left unassigned and treated as background. It works on a nearest-neighbour graph. Each star proposes
links to its 10 nearest neighbours in action space, with each action divided by the narrow kernel width of that action. A link exists
if either star proposes it, so every star proposes 10 links but can receive more, for instance a star lying between two clumps.
Links longer than 5 narrow kernel widths are deleted, so that groups cannot span sparse regions.

Stars are then visited in order of decreasing $S$ down to $S=-1$, i.e.\ down to a narrow-kernel density $1/e\approx0.37$ times the
broad one; this floor, chosen with the other settings, lets the outskirts of a clump that lie slightly below the smooth background
still join it. A star with no visited neighbour starts a new peak; otherwise it joins the island of connected visited stars that its
neighbours belong to. A star that connects two islands is their saddle: the two islands merge into one, and the lower of their two
peaks, which from then on no longer grows as a separate peak, receives the \textbf{prominence} $p = S_{\text{peak}} - S_{\text{saddle}}$,
its height above the saddle. A peak that never meets a higher one before the floor is measured from the floor instead,
$p = S_{\text{peak}} - (-1)$; since its true saddle would lie below the floor, this is a lower limit. Stars with $S < -1$ are never
visited and stay unassigned.

The peaks are then examined from the lowest to the highest. A peak with $p \geq 0.1$ and at least 8 members, including the stars folded into it, survives as a group. Otherwise its stars are folded into the higher peak it joined or, if it never joined one, are left unassigned (group label $-1$). After folding, groups of up to 500 stars whose mean $(E, L_z, L_\perp)$ lie within a Mahalanobis distance of 2 of each other are merged. The idea is
related to SigMA \citep{Ratzenbock2023}, without its statistical tests.

\subsection{Tuning and null catalogues}
\label{app:clustering}

The settings were chosen from 864 combinations by how well they recover six objects of \citet{Dodd2023}, L-RL64, ED-4, Typhon,
ED-5, ED-6 and one unnamed group (their group 16), which thus serve as a training set. Eight further objects were held out as a test
set, and of these the Helmi streams and ED-2 are recovered. Two of the held-out objects, Gaia-Enceladus and the hot thick disc, are not
recovered as separate groups: they fall into two of the three largest groups (24\,323 and 27\,499 stars), which the method, built to
find narrow peaks above a smooth background, treats as background.

To estimate how many groups the method finds by chance, we ran it on null catalogues, copies of the sample without real substructure
on the scale of the narrow kernel. Each is built by resampling the stars with replacement and displacing their actions by random
offsets drawn from the broad kernel, which smooths out clumps but keeps the overall distribution of the halo in action space. These
give $16\pm3$ groups (20 catalogues), and lumpier ones with half the offsets $124\pm23$, against 153 in the unmodified data. For each
real group, the number of null groups at least as prominent, divided by the number of real ones, gives a false-discovery rate $q$:
the fraction of chance lumps expected in the list of groups down to that prominence. For the list as a whole $q\approx0.1$, so about
one group in ten is expected to be a chance lump. Too few null groups reach high prominence to give a probability for any single
group, so the significance of Sita rests instead on the test of Sect.~\ref{sec:significance}. To measure completeness we also injected
synthetic groups into null catalogues: Gaussian clouds of 5--50 stars with the shapes in action space of the six training objects,
centred on randomly chosen stars, and counted as recovered when one group holds at least half of their stars and is at least half
made of them. Injected groups of 50 stars are recovered in only 16 per cent of cases, mostly because they fall inside the large
background groups, so we do not claim completeness. We label each group with the letter A and a number.

\subsection{From a group to a structure}
\label{sec:structure}

\begin{figure*}
  \centering
  \includegraphics[width=0.8\textwidth]{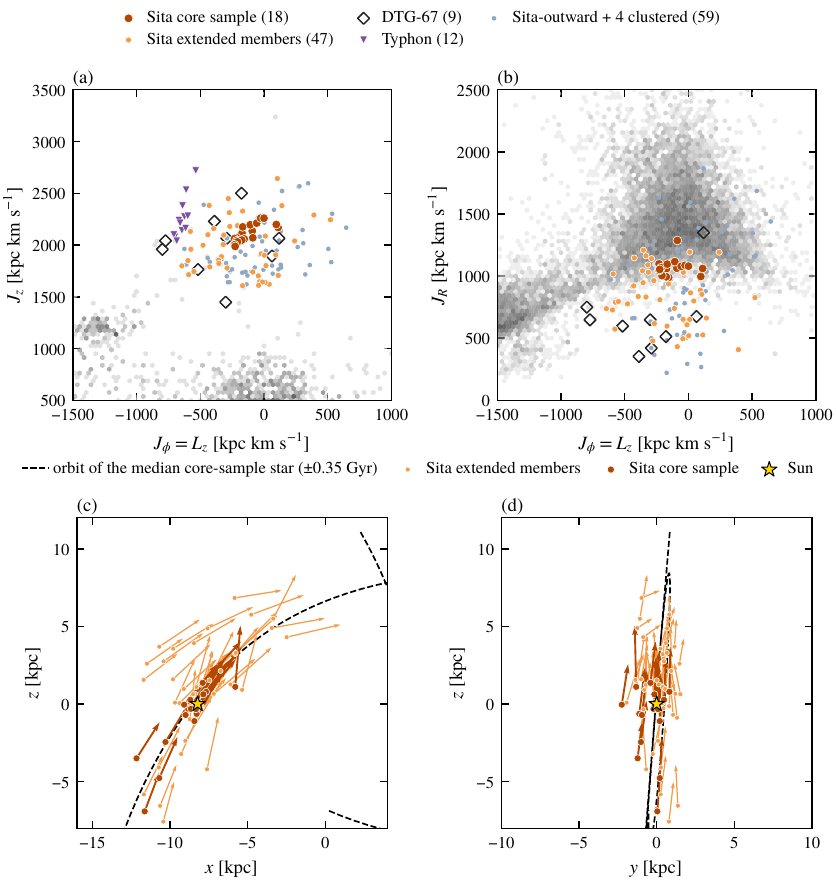}
  \caption{Sita in actions and in space. (a) $J_\phi$--$J_z$ and (b) $J_\phi$--$J_R$ of the core sample (dark orange)
  and extended members (light orange), with Sita-outward and the four outward-moving clustered stars (blue-grey), DTG-67 (open diamonds), Typhon
  (triangles) and all sample stars within 3\kpc\ (grey density). (c) $x$--$z$ and (d) $y$--$z$ positions with
  velocity arrows (1\kpc\ per 100\kms), the Sun (star) and the McMillan17 orbit of the median core-sample star (black dashed).}
  \label{fig:discovery}
\end{figure*}

 Group A34 (9 stars at 0.6--7.7\kpc\ from the Sun; Fig.~\ref{fig:discovery}) stood out among the 150 groups we inspected (those with $q<0.11$, apart from the two largest groups, A0 and A2, of 31\,074 and 27\,499 stars, which hold a diffuse part of the
halo and the hot thick disc): all its
members are on polar orbits and all move inward and upward. Group A31 lies next to A34 in integrals of motion (the Mahalanobis distance between their mean $(E, L_z, L_\perp)$, in units of their combined spread, is 2.4, just above our merging
threshold of 2), and its largest subset of stars sharing an orbital plane (13 stars) also moves upward, while nine of them move inward as in A34. We call the combined 22 upward-moving stars the \emph{clustered stars}. Eighteen of these move inward ($\vR<0$\kms) and form the \emph{core sample} of the structure we call Sita; the other four, all from A31, move outward.

We use the 100 nearest stars\footnote{The largest neighbourhood of the significance test; beyond it the expected field fraction rises from one sixth to over one third. The results below hold for 50--200
neighbours and for field samples (defined below) ending at ranks 300--800.} in action space to the median actions of the 22 clustered stars among the stars of our final sample (Table~\ref{tab:cuts})
within 3\kpc\ of the Sun, together with the upward-moving action neighbours within 8\kpc\ of the Sun near the plane
containing the Sun and the Galactic centre. The 47 of these that move inward and upward, and are not already in the
core sample, are the \emph{extended members}; with the 18 core-sample stars they form the 65-star Sita sample
characterised in Sect.~\ref{sec:characteristics} (Fig.~\ref{fig:discovery}). The 55 that move outward and upward on
similar orbits, which we call \emph{Sita-outward} for brevity although whether they belong to Sita is left open, are
discussed with the four outward-moving clustered stars of A31 in Sect.~\ref{sec:outward}. As \emph{field stars} we
take the stars within 3\kpc\ ranked 101--400 in action distance from the clustered stars' median actions: stars on
similar orbits that are not counted as members. Selecting a core with a clustering algorithm and then adding stars
close to it in integrals of motion follows \citet{Koppelman2019} and \citet{Dodd2023}; the extended members do not
enter the significance test, and their field contamination is estimated in Sects.~\ref{sec:significance}
and~\ref{sec:outward}. The 3\kpc\ scale was fixed before the identification of Sita; the 8\kpc\ scale was chosen
afterwards to collect more members and is not used by the significance test (Sect.~\ref{sec:significance}), which
considers only stars within 3\kpc\ and does not use the member list either. %

\section{Significance and robustness}
\label{sec:robustsec}

\subsection{Significance of the one-way motion}
\label{sec:significance}

To test whether a phase-mixed halo could produce Sita, we build mock catalogues in which each star's
$(\vR, \vz)$ is reversed with $0.5$ probability. This retains every star's position, energy, angular momentum
and actions, so the density in action space and every selection cut are unchanged; it is only the preferred direction that is smoothed out. In the data and in each mock we take every star within 3\kpc\ of the Sun
as a centre, count how many of its 25, 50 and 100 nearest neighbours in actions move upward, and score the
split by its two-sided binomial probability. The largest score anywhere in a mock is its most lopsided
neighbourhood, i.e.\ the one whose up/down split is least likely if directions are random, so comparing Sita with the distribution of these maxima includes the look-elsewhere effect.
The test was defined before Sita's members were selected, and no member list enters it.

\begin{figure*}
  \centering
  \includegraphics[width=\textwidth]{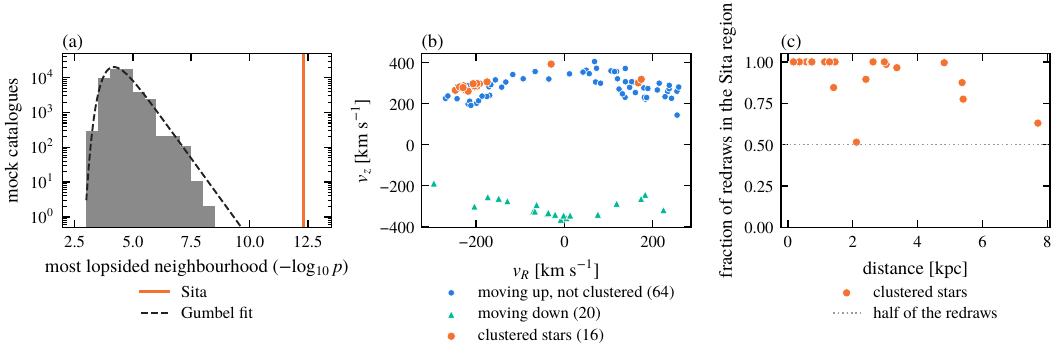}
  \caption{(a) Score of the most lopsided neighbourhood anywhere in each of 52\,000 phase-mixed mock
  catalogues (grey; dashed: Gumbel fit) and the value around Sita (orange). (b) $\vR$--$\vz$ of the 100 stars within 3\kpc\ nearest to the
  clustered stars' median actions (80 move upward). (c) Fraction of redraws within the measurement uncertainties in which each of the 22 clustered stars stays in the Sita
  region; the dotted line marks half of the redraws. In (b), the clustered stars with $\vR>0$\kms\ are outward-moving stars of A31,
  not members of Sita's core sample.}
  \label{fig:significance}
\end{figure*}

Centred on the best-scoring core-sample star, 85 of the 100 nearest stars move upward ($-\log_{10}p = 12.3$; 80 around the clustered stars' median actions). In 52\,000 mocks (a first run of 2\,000 and one further run of 50\,000, both fixed in advance), the most lopsided
neighbourhood anywhere never exceeds $-\log_{10}p = 8.4$, so the global probability of a signal as strong as
Sita's is below $2\times10^{-5}$ (4.3$\sigma$). A Gumbel distribution fitted to the mock maxima, which matches
them to the 99.9th percentile and overestimates their extreme tail, gives $p \approx 3\times10^{-8}$
(5.5$\sigma$). Figure~\ref{fig:significance} shows the null
distribution, the up/down split of the neighbours and the stability of the core sample under measurement uncertainties.
The upward stars move in two groups, inward (Sita) and outward (Sita-outward, Sect.~\ref{sec:outward}). The inward-moving stars alone give 21--22 stars moving upward
against 0 in the mirror quadrant (outward and downward, which share the same actions) among the 25 nearest stars, a local $p \approx 10^{-6}$, or $p \approx 0.01$ after the full look-elsewhere correction.

\subsection{Independent checks}
\label{sec:checks}

Four further results do not depend on the one-way motion test.
(i) The clump was found directly by the clustering algorithm (Sect.~\ref{app:clustering}).
(ii) When parallaxes, proper motions and radial velocities are redrawn within their uncertainties and the actions
recomputed, a median of 21 of the 22 clustered stars stay in the Sita region, and every one of them stays in it in more than half of the redraws (Fig.~\ref{fig:significance}c).
(iii) The core sample and extended members are more metal-poor than field stars on the same orbits: Pristine
median \feh$=-2.30$ (33 stars) against $-1.72$ (167 stars), Mann--Whitney $p = 3\times10^{-7}$.
(iv) In the lighter MWPotential2014 \citep{Bovy2015} the core sample remains compact in actions (Sect.~\ref{app:robust}).

\subsection{Measurement uncertainties and the potential}
\label{app:robust}

\paragraph{Measurement uncertainties.} We redrew the corrected parallax, proper motions and radial velocity of each
clustered star 200 times, and recomputed each redraw's actions with our own St\"ackel-fudge code. To remove the 1--4 per cent difference between this code and the catalogue's \textsc{agama} actions, we added the change in each action to the catalogue value. A median of 21 of the 22 clustered stars stay within the Sita region, i.e.\ no farther from the core sample's median actions, in kernel widths, than the farthest clustered star in the catalogue; every star stays in more than half of the redraws, 16 in more than 90 per cent, and
every star always moves upward. Redrawing every star within 8\kpc\ of the Sun and 1.5\kpc\ of the plane containing the Sun and the Galactic
centre 30 times leaves 80--90 of the 100 nearest stars moving upward (86 with the catalogue values).

\begin{figure*}
  \centering
  \includegraphics[width=0.8\textwidth]{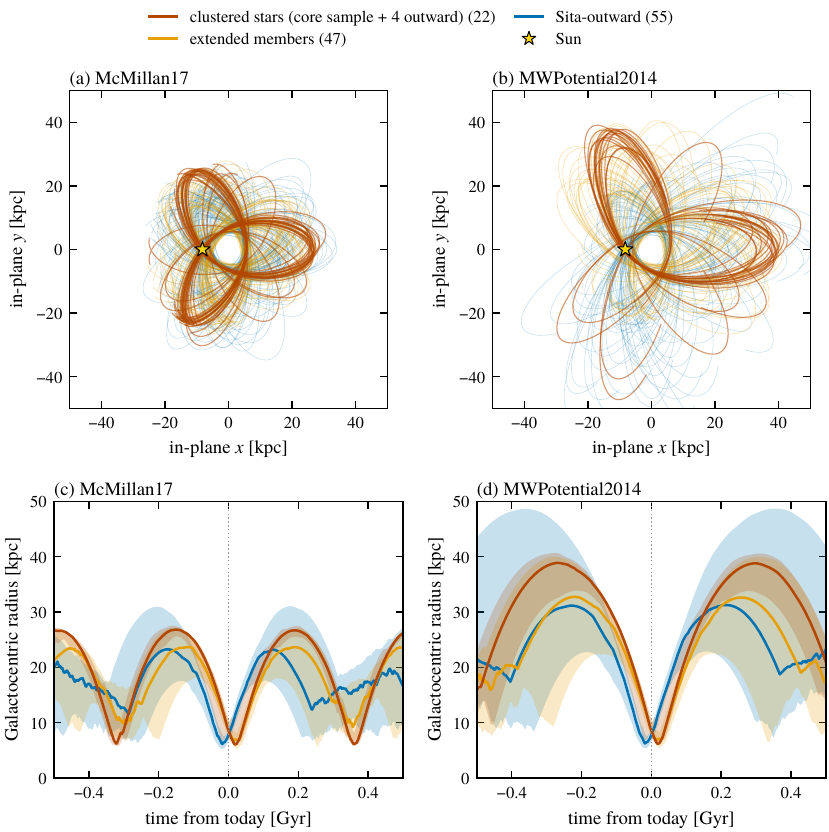}
  \caption{Orbits of Sita's stars over $\pm0.5$\,Gyr in McMillan17 (left) and MWPotential2014 (right). (a, b) Face-on view of
  the core sample's orbital plane, for the 22 clustered stars (the core sample and the four outward-moving stars of A31), the extended members and Sita-outward. (c, d) Distance from
  the Galactic centre against time: median (line) and 16--84 per cent range (band) of each group. All three groups follow the same
  orbit and reach pericentre within $\sim$45\,Myr of each other (Sita-outward passed it about 18\,Myr ago, and Sita's stars are about 25\,Myr before it);
  the lighter MWPotential2014 stretches the orbits without changing their phases, and the core sample is much tighter than the
  extended members and Sita-outward.}
  \label{fig:mwp14}
\end{figure*}

\paragraph{Potential.} %
Changing the halo mass by $\pm20$ per cent or flattening the halo ($q=0.8$) leaves 86--91 of
the 100 nearest stars in the same volume moving upward (88 with the unmodified potential; these counts use our own
St\"ackel-fudge code in an analytic approximation of McMillan17, which explains the difference from the 86 found with the
catalogue actions above). In the lighter MWPotential2014 \citep{Bovy2015}, rebuilt in \textsc{agama}
(circular speed 204 against 227\kms\ at 15\kpc), we recomputed the actions of the 19\,170 sample stars within
3\kpc. The orbits stretch (core-sample apocentre 26.8 to 38.7\kpc, pericentre 5.7 to 6.0\kpc) but keep their shape and
the energy order of the stars (Fig.~\ref{fig:mwp14}). No field star is closer to the core sample's median actions than
the core sample's median member in either potential. Of the 100 stars nearest to the median actions of the 18 core-sample stars, 78 move upward in McMillan17 and 74 in
MWPotential2014, and 80 of them are the same stars (78 rather than the 80 of Sect.~\ref{sec:significance}, because here the
centre is the median of the 18 core-sample stars rather than of all 22 clustered stars). We did not repeat the full mock test in MWPotential2014.

\section{Properties of Sita}
\label{sec:characteristics}

\subsection{Orbits and kinematics}
\label{sec:orbits}

Sita's detected stars lie 0.2--8.0\kpc\ from the Sun (16--84 per cent range 0.6--5.3\kpc) and all move steeply upward through the disc, at
$(\vR, \vphi, \vz) \approx (-200, -15, +280)$\kms\ for the core sample (Fig.~\ref{fig:discovery}d). Their orbits are
polar ($\Lz/|\boldsymbol{L}| \approx -0.07$) and moderately eccentric (Table~\ref{tab:props}); integrated
in the \citet{McMillan2017} potential they trace the same three-lobed rosette, with the stars now about
25\,Myr before pericentre. The core sample is seen nearly end-on: it is stretched along its direction of motion,
which points from the Sun towards $(l, b) \approx (180\degr, -56\degr)$, and its stars are ordered in
orbital phase along this direction.

\begin{table}
  \centering
  \caption{Properties of Sita (median and 16--84 per cent range), McMillan17 potential.}
  \label{tab:props}
  \setlength{\tabcolsep}{4pt}
  \begin{tabular}{lcc}
    \hline
    Quantity & Core sample & Extended members \\
     & (18 stars) & (47 stars) \\
    \hline
    $E$ ($10^3$\,km$^2$\,s$^{-2}$) & $-118.3^{+0.8}_{-1.5}$ & $-122^{+5}_{-13}$ \\
    $J_R$ (\kpckms) & $1066^{+31}_{-64}$ & $830^{+210}_{-250}$ \\
    $J_\phi = \Lz$ (\kpckms) & $-161^{+142}_{-57}$ & $-208^{+240}_{-228}$ \\
    $J_z$ (\kpckms) & $2093^{+109}_{-54}$ & $1905^{+326}_{-201}$ \\
    \rperi, \rapo\ (kpc) & 5.7, 26.8 & 5.8, 23.8 \\
    eccentricity & 0.65 & 0.60 \\
    distance (kpc) & $1.3^{+2.6}_{-0.8}$ & $2.5^{+3.6}_{-1.7}$ \\
    \feh\ (Pristine) & $-2.46$ (7) & $-2.28$ (26) \\
    \hline
  \end{tabular}
\end{table}

\subsection{Chemistry and colour--magnitude diagram}
\label{sec:chemistry}

\begin{figure*}
  \centering
  \includegraphics[width=0.8\textwidth]{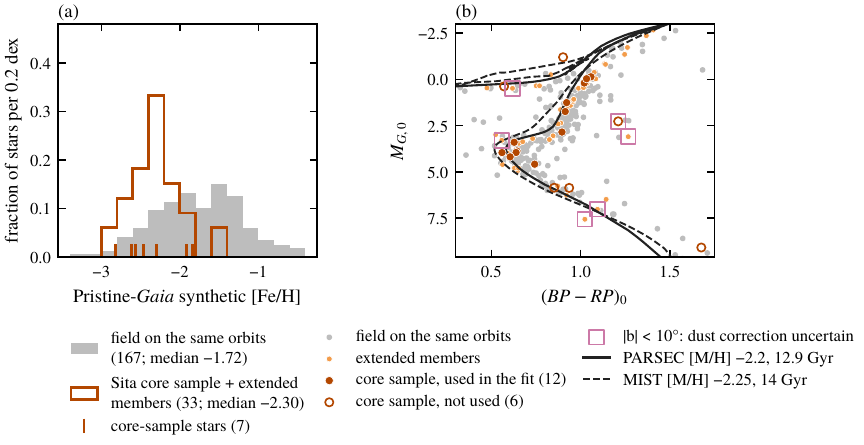}
  \caption{(a) Pristine-\textit{Gaia} \feh\ of the core sample and extended members (orange) and of 167 field stars on
  the same orbits (grey); ticks mark the core-sample stars. (b) \textit{Gaia} DR4 colour--magnitude
  diagram, corrected for dust, with PARSEC ([M/H]$=-2.2$, 12.9\,Gyr, \textit{Gaia} DR4 passbands; solid) and MIST ([M/H]$=-2.25$, 14\,Gyr; dashed)
  isochrones, drawn from the main sequence to the early asymptotic giant branch. Filled core-sample symbols are the 12 stars used in the isochrone
  fit; open ones are not used (horizontal-branch and asymptotic-giant-branch stars, $M_G>5$, $|b|<10\degr$).
  Squares mark Sita stars at $|b|<10\degr$, for which the dust correction is uncertain.}
  \label{fig:chem}
\end{figure*}

Pristine-\textit{Gaia} synthetic photometry gives \feh\ for 33 of the 65 stars, with a median of $-2.30$
(Fig.~\ref{fig:chem}a). Spectroscopic values from LAMOST DR7 \citep{Cui2012,Luo2015} and APOGEE DR17
\citep{Majewski2017,Abdurrouf2022} agree with the Pristine scale
to within 0.06--0.16\,dex on shared stars, and the core-sample giants with APOGEE and GALAH DR3 \citep{Buder2021} abundances, including one
extended member, are $\alpha$-enhanced ($[\mathrm{Mg/Fe}] \approx +0.3$). The colour--magnitude diagram (Fig.~\ref{fig:chem}b) shows an old,
metal-poor population: a turnoff and subgiants, a red giant branch and a blue horizontal-branch star. Fitting
the main sequence, subgiants and giants of the 12 core-sample stars brighter than $M_G = 5$ that are neither on the horizontal or
asymptotic giant branch nor at $|b|<10\degr$, with PARSEC isochrones in the \textit{Gaia} DR4 passbands at the core sample's metallicity
(Pristine \feh$=-2.46$, i.e. [M/H]$\approx-2.2$ for $[\alpha/\mathrm{Fe}]=+0.3$), gives an age of
$12.9^{+0.3}_{-0.5}$\,Gyr, at the oldest isochrone of the grid (13.2\,Gyr); MIST isochrones at the same
metallicity are bluer than the giants and place the age at the oldest grid value (14\,Gyr), so we quote
only that the population is older than $\sim12$\,Gyr. Three independent dust corrections agree with ours to 0.01\,mag,
so the giants' remaining offset of 0.04--0.07\,mag to the red of the models is not due to dust (Sect.~\ref{app:isochrones}, Fig.~\ref{fig:isochrones}).

\subsection{Isochrone fits}
\label{app:isochrones}

\paragraph{Models and photometric system.} We compare the colour--magnitude diagram of the core sample with two independent sets of
isochrones, PARSEC v1.2S \citep{Bressan2012,Chen2019} and MIST v1.2 \citep{Dotter2016,Choi2016}. Both are computed for solar-scaled
abundances, so their metallicity is the total metal content [M/H]$=\log(Z/X)-\log(Z/X)_\odot$ rather than the iron abundance. For an
$\alpha$-enhanced population a solar-scaled isochrone of [M/H]$\approx$\feh$+\log_{10}(0.638\times10^{[\alpha/\mathrm{Fe}]}+0.362)$
reproduces the $\alpha$-enhanced one \citep{Salaris1993}; for $[\alpha/\mathrm{Fe}]=+0.3$ this adds 0.21, so the core sample's Pristine
\feh$=-2.46$ corresponds to [M/H]$\approx-2.25$. We interpolate MIST linearly between its grid isochrones at equal ``equivalent evolutionary phase'' (EEP, the label that
\citealt{Dotter2016} give to the same evolutionary stage on every track and use to interpolate between tracks) to 0.05\,dex in [M/H] and 0.01\,dex in log age; the
PARSEC grid covers $-2.2\le$\,[M/H]\,$\le-1.0$ in steps of 0.1\,dex and log age 9.90--10.12. Each \textit{Gaia} release calibrates its
magnitudes on its own passbands, so model magnitudes must be computed for the same ones. PARSEC provides the \textit{Gaia} DR4 passbands
directly (CMD~3.9); MIST provides only those of EDR3 \citep{Riello2021}, so we move the MIST colours and magnitudes to the DR4 scale by the
median DR4$-$DR3 differences of 18\,762 local stars measured in both releases, $+0.008$\,mag in BP$-$RP and $+0.017$\,mag in $G$
(DR3 photometry is that of EDR3). For PARSEC, the DR4 and EDR3 passbands differ by 0.004\,mag in colour for these stars.

\paragraph{Dust.} The reddening is the \citet[SFD]{Schlegel1998} value $E_\mathrm{SFD}$, which measures the dust along the whole line of
sight, scaled to the part in front of each star by assuming the dust lies in a layer of scale height $h=125$\,pc,
\begin{equation}
  E(B-V) = E_\mathrm{SFD}\left[1-\exp\left(-\frac{d\,|\sin b|}{h}\right)\right] ,
  \label{eq:dust}
\end{equation}
as in \citet{Bonifacio2000}, but without their reduction of SFD values above 0.10\,mag (applying it changes the PARSEC age at the core sample's
metallicity from 12.9 to 13.0\,Gyr); $A_G=2.137\,E$, $A_\mathrm{BP}=2.763\,E$ and $A_\mathrm{RP}=1.604\,E$, which we fitted on 68\,523 sample stars by comparing their DR4 magnitudes with the
dust-corrected magnitudes of the Pristine-\textit{Gaia} catalogue \citep{Martin2024}, whose reddening is the same SFD map. %
We take an uncertainty $\sigma_E=0.3E+0.01$. Three independent estimates agree with this correction for the core sample:
the stellar-reddening map of \citet{Mudur2023}, scaled in the same way ($+0.003$\,mag in E(BP$-$RP), median over 10 stars), and the
per-star StarHorse extinctions \citep[$-0.007$, 12 stars;][]{Anders2022}; GSP-Phot \citep{Andrae2023} gives $+0.04$, and $+0.14$ for the
extended members, which exceeds the whole SFD column; GSP-Phot is known to overestimate extinction where it is low, because it does not allow
negative values \citep{Andrae2023}. The age at fixed metallicity is
the same (12.9--13.0\,Gyr) with SFD, Mudur et al. and StarHorse.

The likelihood of each isochrone is given in Appendix~\ref{app:likelihood}. We fit the main sequence, subgiant and red giant branch only; the horizontal branch and asymptotic giant branch depend on mass loss on the
giant branch, so stars on them are not used.

\begin{figure*}
  \centering
  \includegraphics[width=0.8\textwidth]{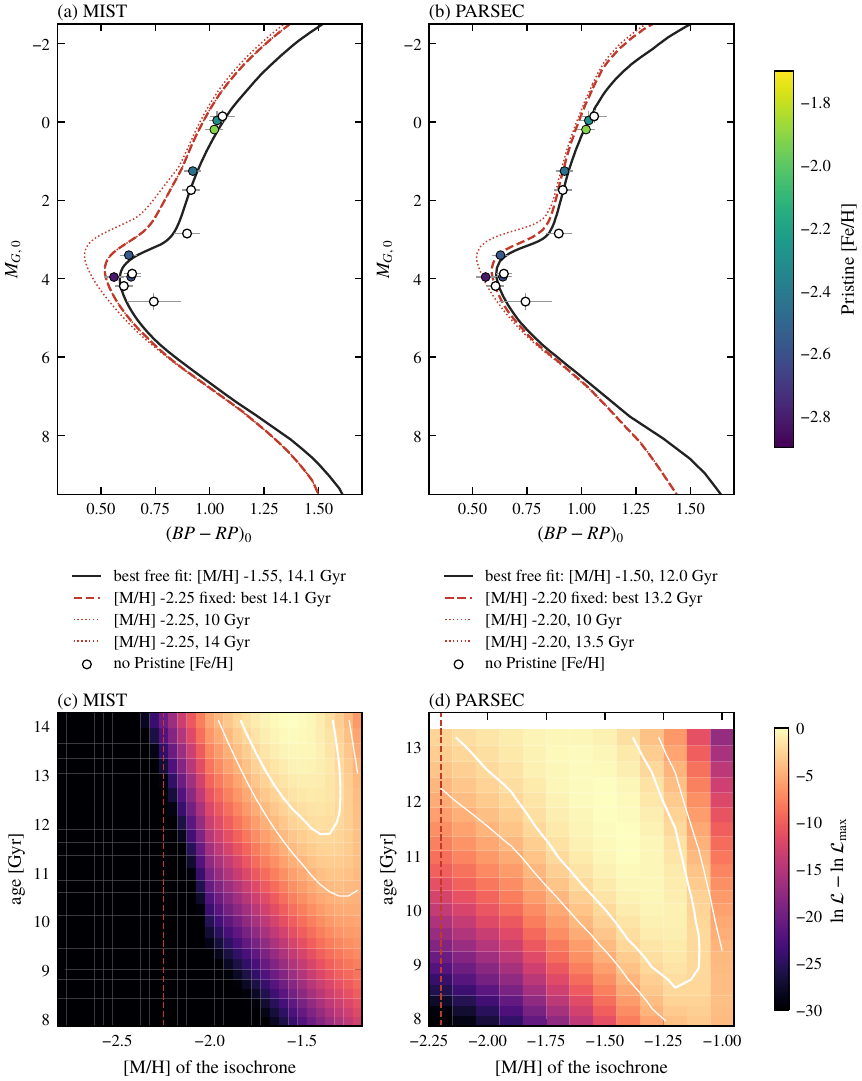}
  \caption{Isochrone fits to the 12 core-sample stars used (main sequence to giant branch, $M_G<5$) with MIST (left; EDR3 passbands
  moved to the DR4 scale) and PARSEC (right; \textit{Gaia} DR4 passbands). Top: data coloured by Pristine \feh\ (open: no \feh) with the
  best free fit (black), the best age at the core sample's metallicity (red dashed) and 10 and 13.5--14.0\,Gyr at that metallicity (dotted);
  the curves are the best grid points. Bottom: log-likelihood over metallicity and age; contours at $\Delta\ln\mathcal{L}=-2.3$ and $-4.6$ (90 and 99 per cent).}
  \label{fig:isochrones}
\end{figure*}

\paragraph{Results.} The fitted stars are the 12 core-sample stars brighter than $M_G=5$, without the blue horizontal-branch star, the
bright star above the giant branch (on the early asymptotic giant branch of the models) and the star at $b=-1\degr$. With [M/H] free,
PARSEC prefers [M/H]$=-1.47\pm0.2$ and $11.6^{+1.1}_{-1.4}$\,Gyr and MIST [M/H]$\approx-1.5$ at its oldest age, because the giants
are redder than metal-poor models. At the core sample's metallicity PARSEC fits only slightly worse ($\Delta\ln\mathcal{L}=2.7$, inside the
95 per cent region) and gives $12.9^{+0.3}_{-0.5}$\,Gyr, at the oldest isochrone of the grid, whereas MIST fits much worse
($\Delta\ln\mathcal{L}=20$) and needs ages beyond 14\,Gyr (Fig.~\ref{fig:isochrones}). Adding the three faint stars ($M_G>5$), which are redder than any metal-poor
main sequence, drives both free fits to [M/H]$\approx-1.3$. With any of the three consistent dust corrections the turnoff lies within
0.01--0.03\,mag of the PARSEC isochrone at the core sample's metallicity, but the giants lie 0.04--0.05\,mag (PARSEC) and 0.06--0.07\,mag (MIST)
to the red; since dust moves giants and turnoff stars alike, this is a limitation of the models for very metal-poor giants in the
\textit{Gaia} bands, not of the dust correction.

\section{Comparison with known structures}
\label{app:known}
\label{sec:novelty}

Very metal-poor stars on polar orbits occupy a crowded part of integral-of-motion space. It contains the LMS-1 stream
\citep{Yuan2020,Malhan2021}, Typhon \citep{Tenachi2022}, Cetus \citep{newberg2009discovery}, the group ED-4 \citep{Dodd2023}
and several dynamically tagged groups \citep{Gudin2021,Shank2022,Shank2022b}. The relations among them are mostly unclear;
one exception is DTG-67, which \citet{Shank2022b} attribute to LMS-1. This section therefore asks two questions. First, is Sita already known, under another name or as part of a published
catalogue? Second, could it be a detached piece of a known structure, for instance a stretch of a known stream that
passes near the Sun, or a part of a nearby group that our clustering split off? We answer them with checks of
increasing strength: shared stars, then shared orbits, for every catalogue we could test, and finally a closer
look at the four structures nearest to Sita in integrals of motion.

Throughout, distances in action space are measured in units of the narrow kernel widths of the clustering
(Sect.~\ref{sec:clustering}), from the median actions of the core sample. As a yardstick, 90 per cent of the core sample's own
members lie within 4.9 kernel widths, so an object several times farther away does not share Sita's orbits.

\subsection{Shared stars}

The simplest test is whether any Sita star already belongs to a published structure. None of the 22 clustered stars is
a member of a group in \citet{Dodd2023}, \citet{Shank2022}, \citet{Shank2022b} or \citet{Gudin2021}, of a stream
in the STREAMFINDER catalogues \citep{Ibata2021,Ibata2024}, or among the 66 LMS-1 stars with spectroscopy of \citet{Malhan2021}. In particular, none of
the 24\,540 stars of the 87 streams of the \textit{Gaia} DR3 STREAMFINDER atlas \citep{Ibata2024} is in Sita (core sample or
extended members) or Sita-outward, whether matched by source identifier or by position within 1\arcsec.

This test is not conclusive on its own. A catalogue built from other data or with other selection cuts can miss
the stars we selected even if it contains the same structure, so we next compare orbits.

\subsection{The STREAMFINDER DR3 atlas}

STREAMFINDER detects streams as thin tracks on the sky, so a stream could be in the atlas through other stars than
ours. We compared the atlas with Sita in three ways, each covering streams that the previous one could not.

\paragraph{Actions of atlas stars.} For the 1132 atlas stars with a radial velocity and $\varpi>0.1$\,mas we
computed actions in our frame and potential (taking the catalogue values for the 66 that are also in our sample).
The nearest lies 11.0 kernel widths from the Sita core sample, more than twice the core sample's own 90 per cent radius.

\paragraph{Sky tracks.} Most atlas stars have no radial velocity, so we also tested positions and proper motions
alone. We projected the orbits of Sita's 65 stars onto the sky and looked for atlas stars within 1\degr\ of
an orbit point, with a tangential velocity within 40\kms\ and a consistent parallax (and a radial velocity within
30\kms\ where one is measured). To know how many matches chance alone gives, we repeated the search with the same
orbits run in the opposite direction. Fewer atlas stars match Sita's orbits (108) than the reversed ones (207), and
only two atlas stars with a measured radial velocity match, in New-8 and stream 51. The streams closest to Sita in
metallicity and orbit are still clearly different: the very metal-poor New-4 (stream 17, \feh$=-2.7$, within
2\kpc\ of the Sun) moves downward, on an orbit whose angular momentum points 160\degr\ away from Sita's; New-8
(stream 27, \feh$=-2.2$) has an orbital plane within 5\degr\ of Sita's, but proper motions that differ by
$\sim\!17\,\mathrm{mas\,yr^{-1}}$ from those Sita's orbits predict along its track.

\paragraph{Whole orbits.} Streams far from the Sun, or with few measured velocities, escape both tests above, so
we fitted one orbit to each of the 87 streams. Starting from the member nearest the stream's centre, we adjusted
its distance, proper motion and radial velocity until the orbit, integrated in McMillan17, matched the members'
positions, proper motions, parallaxes and, where measured, radial velocities. Refitting at 0.7--1.4 times the
best distance gives the range of acceptable orbits, and we kept the one closest to Sita, so that the test favours a
match. The fits reproduce published orbits (GD-1: \rperi$=13.9$, \rapo$=27.2$\kpc), but are poor for wide streams
such as LMS-1, which we treat separately below. The closest stream in actions is NGC\,7492, at 8.6 kernel widths,
with an orbital pole 121\degr\ from Sita's (its fit rests on a single radial velocity; the cluster itself, whose orbit
is fully measured, has its pole 78\degr\ from Sita's, see below); the very metal-poor Sylgr and New-4 lie 12.7 and 13.7 widths away and
orbit in Sita's plane but in the opposite sense. None of the 24 bound streams whose orbits pass within 3\kpc\ of the
Sun follows Sita's orbits.

That STREAMFINDER did not find Sita is expected: Sita is seen end-on and spread over tens of degrees on the
sky, far from the thin-stream template the atlas searches for (20\degr\ arcs, 50\,pc wide).

\subsection{The \citet{Dodd2023} groups}

These groups were found in the same space as Sita (integrals of motion of local halo stars), so they are the most
likely place for Sita to have been seen before. All lie within 2.5\kpc\ of the Sun and have full DR4 phase-space
data, so we compared their members' actions with Sita's directly. No member of any group comes within 19 kernel
widths of the Sita core sample; the nearest group is ED-4 (median 28.4 widths), followed by the Helmi streams (34.1).

\subsection{Globular clusters}

Sita could also be debris of a surviving globular cluster. For the 123 bound Milky Way globular clusters with
distances, line-of-sight velocities and \feh\ from \citet{Harris1996} and proper motions from \citet{Vasiliev2021},
we computed actions in the same way, at the catalogued distance and at 0.9 and 1.1 times it, to allow for distance
uncertainties. None falls within the core sample's 90 per cent radius. The closest, NGC\,7492, comes within 9.4 kernel widths
only at a shifted distance, orbits in a plane 78\degr\ from Sita's and has \feh$=-1.51$; the metal-poor M53 and
NGC\,5053 (12.5 and 18.5 widths) orbit in planes 77\degr\ and 66\degr\ away; Palomar\,4 ($\rapo\approx106$\kpc,
\feh$=-1.48$) differs in every respect.

\subsection{The nearest structures: could Sita be a detached piece?}

Four known structures come closest to Sita in integrals of motion, and for each we ask whether Sita could be part of
it.

\begin{figure*}
  \centering
  \includegraphics[width=\textwidth]{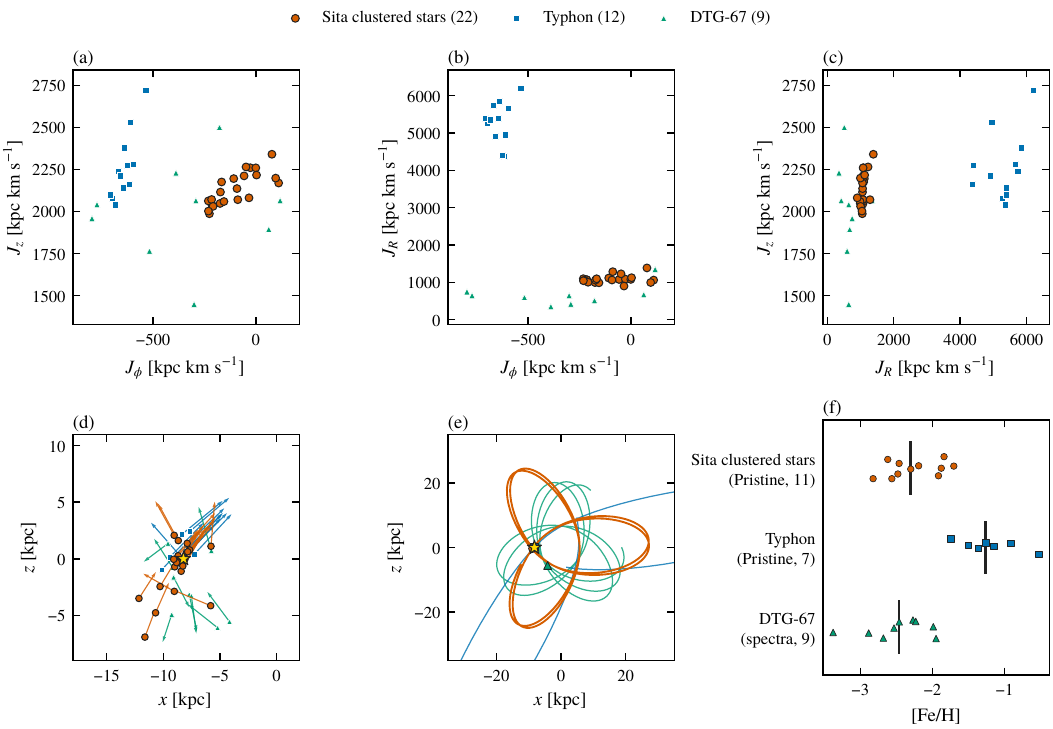}
  \caption{Sita's 22 clustered stars against Typhon \citep[members of][]{Dodd2023} and DTG-67 \citep{Shank2022b}. (a--c) Actions.
  (d) $x$--$z$ positions with velocity arrows (1\kpc\ per 100\kms); the star marks the Sun. (e) $x$--$z$ orbits over
  $\pm1$\,Gyr of one star per object, the one closest to the object's median energy (marker: its position today).
  (f) \feh: Pristine for Sita and Typhon, the adopted values of \citet{Shank2022b} for DTG-67 (spectroscopic for 8 of its 10 stars); bars mark the medians.}
  \label{fig:dtg67}
\end{figure*}

\paragraph{DTG-67} (Fig.~\ref{fig:dtg67}). \citet{Shank2022b} give DTG-67 ten members with
$\langle$\feh$\rangle=-2.39$ and $(J_R, J_\phi, J_z)=(603, 358, 1989)$\kpckms\ in their sign convention
($J_\phi\approx-300$ in ours). It is the nearest catalogued group and has Sita's metallicity, but its nine members
in our catalogue have lower $J_R$, i.e.\ smaller apocentres, and lie 6.7--17.7 kernel widths from the core sample. About half
of them ascend through the disc and the rest descend (4 of 9 ascending), indicating phase-mixing, whereas all of
Sita's stars ascend (Sect.~\ref{sec:orbits}). No Sita star (core sample or extended member) is a DTG-67 member; the one shared star belongs to Sita-outward
(Sect.~\ref{sec:outward}). Sharing an orbital plane is not evidence either way, because every polar orbit near the
Sun contains the Sun--centre line. Sita is therefore not a piece of DTG-67, although both could come from the
same metal-poor debris; of the two, only Sita is still unmixed.

\paragraph{Typhon} (Fig.~\ref{fig:dtg67}). Typhon \citep{Tenachi2022} shares Sita's orbital plane, pericentre and
direction of motion, so the two could in principle be different parts of one orbit. They are not: Typhon is far
less bound ($J_R\approx5000$\kpckms, $\rapo\approx84$\kpc; beyond 100\kpc\ in \citealt{Tenachi2022}) and more metal-rich
(Pristine median $-1.26$, KS $p = 4\times10^{-6}$ against the 33 Sita stars with \feh; LAMOST mean $-1.60$ in \citealt{Tenachi2022}).

\begin{figure*}
  \centering
  \includegraphics[width=\textwidth]{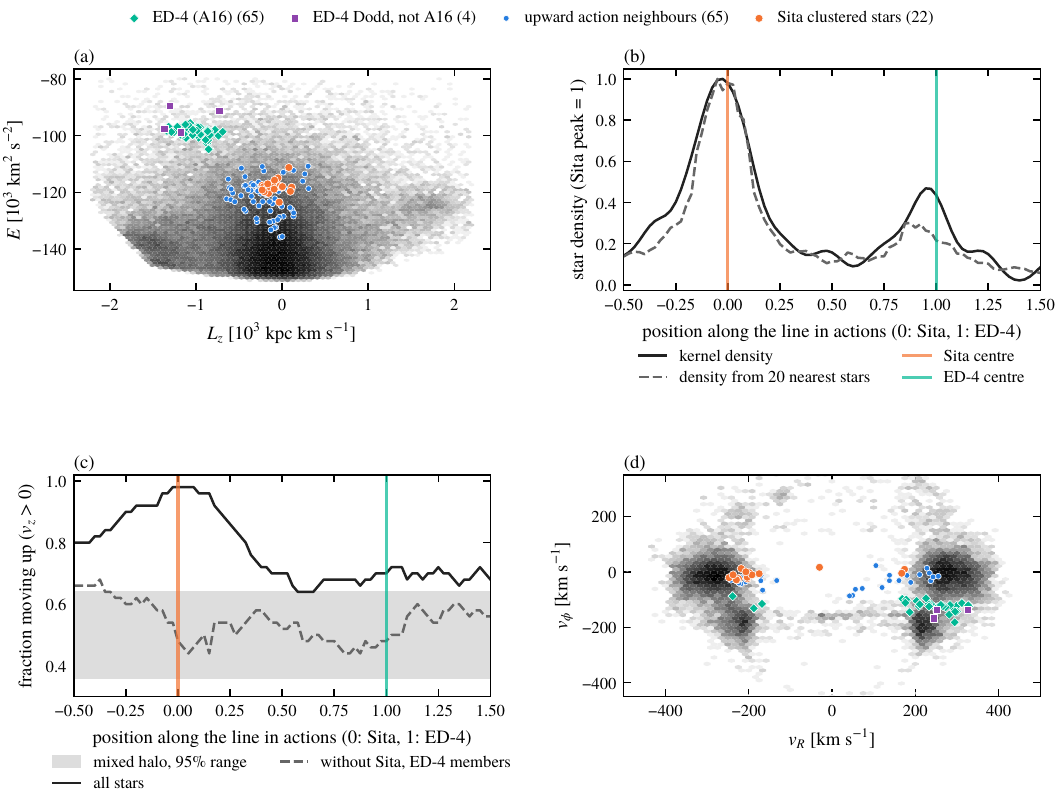}
  \caption{Sita against ED-4. (a) Energy against $\Lz$ for ED-4 (A16 of our clustering, and the four members of \citealt{Dodd2023}
  not in A16), Sita's 65 upward action neighbours and its 22 clustered stars, over the whole sample (grey). (b) Density of sample
  stars along the straight line in actions from Sita's centre (0) to ED-4's (1), from a fixed kernel (solid) and from the 20 nearest
  stars (dashed). (c) Fraction of stars moving upward along the same line, for all stars (solid) and without the Sita and ED-4 members
  (dashed); the band is the 95 per cent range for a phase-mixed halo with 50 stars per neighbourhood. Each neighbourhood spans about
  12 of the 30 kernel widths between the centres, so the solid curve mixes both groups. (d) $\vR$--$\vphi$ of the same stars,
  over the sample stars within 3\kpc\ (grey).}
  \label{fig:ed4}
\end{figure*}

\paragraph{ED-4} (Fig.~\ref{fig:ed4}). ED-4 \citep{Dodd2023} has Sita's Pristine metallicity and a similar $L_\perp$, and
our clustering recovers it as group A16 (20 of the 24 of its 29 members that pass our cuts), so we tested whether the two are
one structure split in two. ED-4 is more energetic ($E=-98.7$ against $-118.3\times10^3$\,km$^2$\,s$^{-2}$), rotates
more ($\Lz/|\boldsymbol{L}|=-0.39$ against $-0.07$) and reaches 43\kpc\ in apocentre instead of 27\kpc. The two
centres are 28.8 kernel widths apart, and a permutation test on the energy distance between the two groups (using
all 22 clustered stars) is never matched in 5\,000 shuffles. If they were one structure, the density of stars would
fall smoothly from one centre to the other. Instead, along the line joining them, the density of the whole sample
drops to 0.19 (0.12--0.25 when the stars are resampled) of the lower peak, so they are two separate peaks with a
valley between them. Near the Sun ED-4 also moves upward (22 of 22 members within 3\kpc), but outward,
$(\vR, \vphi, \vz)=(+249, -124, +288)$\kms, where Sita's core sample moves inward, $(-201, -15, +282)$\kms. ED-4 and Sita
are distinct structures; their equal metallicity leaves a common parent galaxy possible but not required.

\paragraph{LMS-1.} LMS-1 is a wide, very metal-poor polar stream, poorly fitted by a single orbit, so we
compared quantities that are kept along an orbit. For its 95 blue horizontal-branch and RR Lyrae members \citep{Yuan2020}, 7--27\kpc\ from the Sun,
we took their distances and radial velocities and \textit{Gaia} DR3 proper motions from the compilation of
Monty et al. (in review; Zenodo record 22312829) and computed actions in our potential and frame. Their radial actions are much lower than Sita's
(median 244\kpckms\ and 95th percentile 691\kpckms, against 989--1286\kpckms\ for the core sample; typical uncertainty 37\kpckms),
and none lies inside Sita's clump: the nearest is 8.8 kernel widths from the core sample's centre, against 4.9 for the
core sample's own members. In an axisymmetric potential, precession changes the longitude of an orbital pole but not its
latitude, which is set by $\Lz/|\boldsymbol{L}|$. On average this also differs (median $-0.22$ for the LMS-1 members,
$-0.07$ for Sita), although 16 members have values within the core sample's range; all of them have
$J_R<850$\kpckms. Sita is therefore not part of the stream today. Because the real potential is not exactly
axisymmetric, we also integrated both back 3\,Gyr with the LMC or a triaxial halo. The pole gap stays at least
49\degr\ in most cases, but falls to 15\degr\ in one triaxial halo ($p=0.9$, $q=0.8$), so an older common origin
cannot be excluded.

\subsection{Summary}

Sita shares no star with any catalogue we tested, and no catalogued stream, group or globular cluster follows its
orbits: the closest lie at least 8.6 kernel widths away, against 4.9 for the core sample's own members. Of its four
nearest neighbours in integrals of motion, none can contain Sita; DTG-67, ED-4 and LMS-1 may share a parent
with it, while Typhon, about one dex more metal-rich, is unlikely to. No stream track in the galstreams library \citep{Mateu2023} lies on its orbit either. Nor does any of the 21 stream candidates found by \citet{Ferguson2026} with \textit{Gaia} DR4 proper motions and DELVE DR3 photometry. We sampled each along its track at its distance and mean proper motion; only the extension of Ravi and Mfolozi touch any of Sita's orbits, each through one or two orbits that cross its track at 20--35\degr, and the same orbits with reversed velocities touch one candidate in the same way. We conclude that Sita is a new structure.

\paragraph{Why Sita is new to DR4.} Sita is new to DR4 largely because of its radial velocities: in DR3 only 7 of
the 22 clustered stars pass our cuts, the local halo sample within 3\kpc\ is half as large (8447 against 19\,170
stars), and the same one-way test gives $p\approx3\times10^{-3}$.

\section{Sita-outward}
\label{sec:outward}
\label{app:outward}

\begin{figure*}
  \centering
  \includegraphics[width=\textwidth]{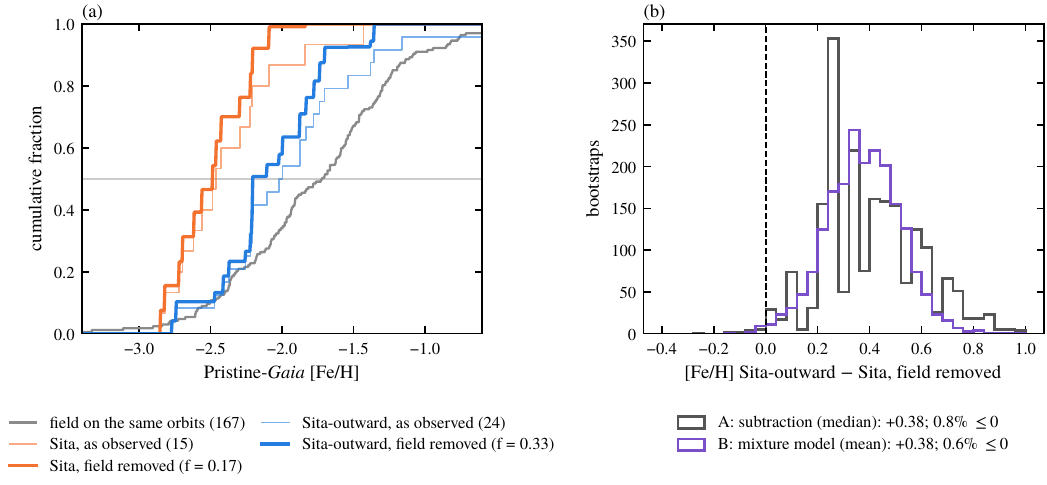}
  \caption{(a) Cumulative Pristine \feh\ distributions of Sita and Sita-outward as observed (thin) and after statistical removal
  of the expected field stars (thick; $f$ is the removed fraction), with the field stars on the same orbits (grey). (b) Sita-outward
  minus Sita after field removal, in 2\,000 bootstrap resamples, for the subtraction method (median) and a mixture model (mean).}
  \label{fig:outward}
\end{figure*}

Sita-outward is the 55 stars moving outward and upward ($\vR>0$\kms, $\vz>0$\kms) among the action neighbours of
the core sample, besides the four outward-moving clustered stars from A31. Because reversing $(\vR, \vz)$ keeps a star's
orbit, phase-mixed field stars fill a velocity quadrant and its mirror equally, so the number of stars moving
inward and downward estimates the field stars in Sita-outward: about one third, against one sixth for
Sita. Among the 100 nearest stars within 3\kpc\ (15 Sita and 24 Sita-outward stars with \feh), removing that field contribution statistically, assuming it has the metallicity distribution of
field stars on the same orbits, Sita-outward remains more metal-rich than Sita by 0.39\,dex
(16--84 per cent range 0.24--0.51; $p=0.004$ for equal means), 0.40--0.43\,dex with giants only (Fig.~\ref{fig:outward}). Its stars are not
Sita's stars shifted along a common orbit, and in our tests an angle--frequency test \citep[e.g.][]{SandersBinney2013} could not
separate stream stars from field stars this close to the Sun, where all stars share nearly the same orbital
phase. Whether Sita-outward is a second wrap of Sita or a separate structure therefore remains open.

\section{Origin and environment}
\label{sec:origin}

\subsection{Nature of the progenitor}
\label{sec:progenitor}
\label{sec:mass}
\label{app:progenitor}

\begin{figure*}
  \centering
  \includegraphics[width=\textwidth]{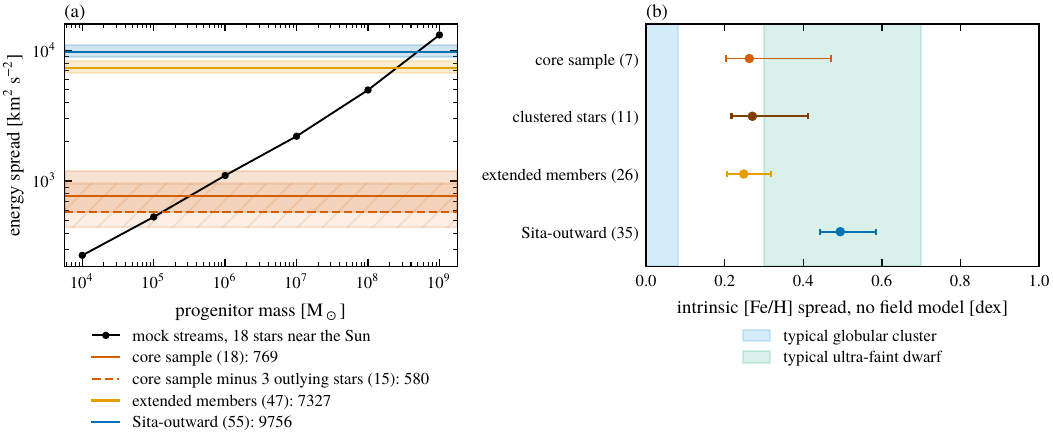}
  \caption{Sita against mock streams of different progenitor masses. (a) Intrinsic energy spread of the mock streams (18 stars near
  the Sun; line) and of each group of Sita (horizontal lines with 16--84 per cent bands). (b) Intrinsic \feh\ spread of each group (number of stars with \feh\ in brackets),
  counting all stars as members, against the typical ranges for globular clusters and ultra-faint dwarfs.} 
  \label{fig:progenitor}
\end{figure*}

We generated mock streams by particle spray \citep{Fardal2015}, releasing stars from the Lagrange points every
1\,Myr (at a constant rate, rather than in bursts at pericentre as in \citealt{Fardal2015}) for 3\,Gyr along the orbit of the core sample in the static McMillan17 potential, for progenitor masses of
$10^4$--$10^9$\Msun, and measured the following quantities for 18 mock stars near the Sun (Fig.~\ref{fig:progenitor}).
\paragraph{Energy spread.} The intrinsic energy spread of the core sample is 769 (576--1199)\,km$^2$\,s$^{-2}$, which the
mocks place at $\sim10^5$--$10^6$\Msun\ (Fig.~\ref{fig:progenitor}a). The extended members and Sita-outward have spreads of 7\,300--9\,800\,km$^2$\,s$^{-2}$, which are upper
limits because they include field stars.
\paragraph{Velocity dispersion.} After removing a linear velocity field (the ordering of the stars along the
orbit), the core sample's dispersions are 10, 10 and 33\kms\ along, out of and across the direction of motion (5, 10 and
12\kms\ without three outlying stars), for uncertainties of about 3\kms. We do not turn these into a mass: the local velocity
dispersion of a stream depends mostly on its orbital phase (it rises near pericentre and at disc crossings, where
our stars are) and on perturbations such as the LMC, rather than on the mass of its progenitor.
\paragraph{Star counts.} Each member we detect is one of the brightest stars of its population, and stands for
the fainter stars that our selection misses at its distance. We took a PARSEC isochrone \citep{Bressan2012} of
$\mathrm{[M/H]}=-2.2$ and 10--13\,Gyr with a \citet{Kroupa2001} initial mass function, and as the visibility limit
the faintest magnitude present in our catalogue at each distance ($G\approx15.8$ at all distances, set by the
radial-velocity selection). Each member then stands for a median of 8--15\Msun\ of living stars. Summed over the
members, the present-day stellar mass is at least 700--800\Msun\ from the core sample alone, and about
$3.5\times10^3$\Msun\ from the core sample and the extended members, counting five sixths of the latter as members.
These are lower limits: they count only the part of the stream inside our volume and the members we identified,
and they ignore extinction and the incompleteness of the radial velocities.
\paragraph{Metallicity spread.} Comparing Pristine with APOGEE and LAMOST for shared stars shows that the
Pristine uncertainties need an extra 0.11\,dex. Fitting a Gaussian plus a field component with the expected one-sixth
of field stars, the extended members have an intrinsic spread of 0.11\,dex (95 per cent range 0.01--0.26) and the seven
core-sample stars with \feh\ 0.27\,dex (0.01--0.73); six LAMOST stars give 0.15\,dex (68 per cent range 0.08--0.31). A globular cluster would show a spread below about 0.05\,dex and an ultra-faint
dwarf a few tenths, so the data cannot yet tell them apart. Fig.~\ref{fig:progenitor}b shows the spreads without the
field model, which are larger because they count the field stars as members.

Taken together, the energy spread gives a lower limit of $10^5$--$10^6$\Msun\ on the progenitor's total mass, because
the core sample was selected as a tight clump, and the star counts a lower limit of $\sim10^3$\Msun\ on its present
stellar mass. %
A mean \feh$\approx-2.3$ with $\alpha$-enhancement allows either a
metal-poor globular cluster or an ultra-faint dwarf galaxy, for which the mass--metallicity relation
\citep{Kirby2013} gives $L_V \sim 10^4$\,L$_\odot$. The intrinsic metallicity spread measured above
cannot yet separate the two \citep{Willman2012}. High-resolution spectra of about ten stars,
measuring the \feh\ spread and the Na--O anticorrelation \citep{Carretta2009}, would decide: with uncertainties of 0.1\,dex, ten stars detect an intrinsic spread of 0.2\,dex at 95 per cent confidence in 95 per cent of cases.

\subsection{LMC and Sagittarius}
\label{sec:environment}
\label{app:satellites}

\paragraph{Set-up.} We integrated the LMC (Hernquist profile of $1.5\times10^{11}$\Msun, the upper end of the range of \citealt{Erkal2019}, with the scale
radius, 17.1\kpc, set as in their work so that $1.7\times10^{10}$\Msun\ lies within 8.7\kpc)
and Sagittarius (Plummer, $4\times10^8$\Msun, the mass of its remnant, \citealt{VasilievBelokurov2020}; scale 1\kpc) back 3\,Gyr in McMillan17
with dynamical friction, their mutual attraction and the reflex acceleration of the Milky Way's centre. The LMC starts at the
centre of \citet{vanderMarel2001}, $(\alpha, \delta)=(81.28\degr, -69.78\degr)$, at 49.59\kpc\ \citep{Pietrzynski2019}, with the
proper motion $(\mu_{\alpha*}, \mu_\delta)=(1.910, 0.229)$\,mas\,yr$^{-1}$ of \citet{Kallivayalil2013} and a line-of-sight velocity of
262.2\kms\ \citep{vanderMarel2002}. Sagittarius starts at M\,54, $(283.764\degr, -30.480\degr)$, at 26.5\kpc\ with 142\kms\ and
$(-2.692, -1.359)$\,mas\,yr$^{-1}$, within 0.01\,mas\,yr$^{-1}$ of the values of \citet{VasilievBelokurov2020}. As controls we used
stars within 3\kpc\ on the same orbits moving downward (164) and on nearby orbits moving upward (156). We then integrated every
star (the controls, Sita's core sample and extended members, and Sita-outward) back 2\,Gyr in the combined, moving potential, and
repeated this for 100 draws of the satellites' present state: distance, proper motions and line-of-sight velocity within
$\pm1.3$\kpc, $\pm0.03$\,mas\,yr$^{-1}$ and $\pm1.5$\kms\ for Sagittarius, $\pm0.54$\kpc, $\pm0.02$\,mas\,yr$^{-1}$ and $\pm3.4$\kms\
for the LMC, and masses of $(2$--$10)\times10^8$ and $(1$--$2)\times10^{11}$\Msun.

\begin{figure*}
  \centering
  \includegraphics[width=\textwidth]{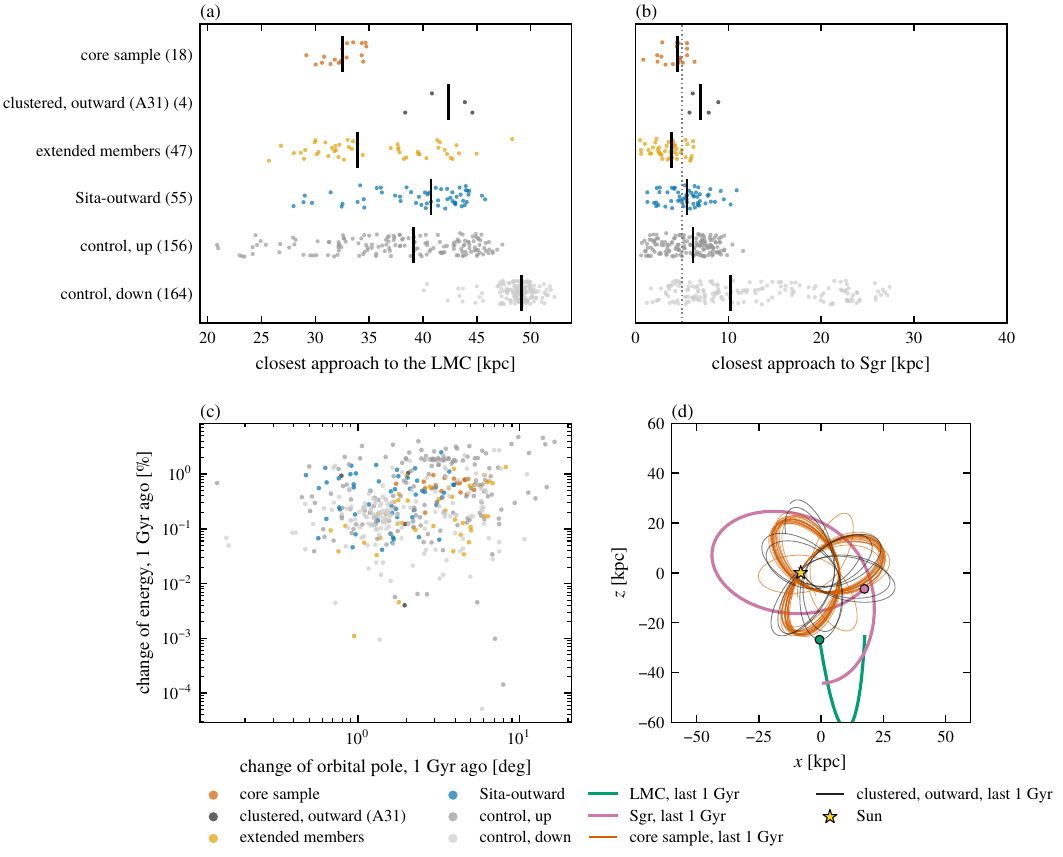}
  \caption{Sita and the satellites. Closest approach of each star to (a) the LMC and (b) Sagittarius over the last 2\,Gyr, for
  Sita's groups and the two control samples (bars: medians; dotted line: 5\kpc). (c) Change of each star's orbital pole and energy
  1\,Gyr ago, with the LMC and Sagittarius against the Milky Way alone. (d) Side view of the orbits of the LMC, Sagittarius and the
  clustered stars over the last 1\,Gyr (circles: the satellites today).}
  \label{fig:satellites}
\end{figure*}

\paragraph{LMC.} The LMC passed its pericentre (47\kpc) 50\,Myr ago and was beyond 200\kpc\ 1\,Gyr ago. The core sample came closest to it
about 0.12\,Gyr ago, at 29--35\kpc\ (median 32\kpc, 31--33 over the draws), and the extended members at 26--48\kpc\
(Fig.~\ref{fig:satellites}a); the upward controls come as close (median 39\kpc, nearest 21\kpc).

\paragraph{Sagittarius.} Sagittarius passes much closer, at its pericentres 0.04 and 0.68\,Gyr ago (15--17\kpc\ from the Galactic
centre), where Sita's orbits cross its path. The median closest approach is 4.5\kpc\ for the core sample (13 of 18 stars within 5\kpc,
nearest 0.8\kpc) and 3.9\kpc\ for the extended members (39 of 47 within 5\kpc), against 6.2\kpc\ for the upward controls (39 per
cent within 5\kpc) and 10.2\kpc\ for the downward ones (17 per cent; Fig.~\ref{fig:satellites}b). Over the draws the core sample's median
stays at 3.0--5.7\kpc, but which of the two pericentre passages is the closer one changes from draw to draw. The encounters are fast (relative
speeds of 340--480\kms), so each changes a star's velocity by only about 2\kms\ (at most 8\kms) for the adopted mass.

\paragraph{Effect on the orbits.} Together the LMC and Sagittarius change each core-sample orbit's pole by 3.4\degr\ and its energy by 0.6
per cent over 1\,Gyr (median), against 1.5--2.9\degr\ and 0.2--0.5 per cent for the controls (Fig.~\ref{fig:satellites}c); the somewhat larger
changes for Sita are consistent with its closer passages of Sagittarius. Sita's
orbital plane lies 12--18\degr\ from Sagittarius', but so do the controls', because polar orbits through the solar neighbourhood share
that plane by geometry, and no Sita star orbits in Sagittarius' sense (Fig.~\ref{fig:satellites}d), as \citet{Tenachi2022} also found for Typhon. Sagittarius was much heavier
before it was stripped, so its effect over the past Gyr may be underestimated here, but none of these encounters is close or slow
enough to have shaped Sita.

\section{Summary and conclusions}
\label{sec:summary}
\label{sec:conclusions}

A blind search of the \textit{Gaia} DR4 local halo in action space finds Sita, very metal-poor stars on polar
orbits that all cross the disc upward and inward 0.2--8.0\kpc\ from the Sun. A phase-mixed halo cannot produce
this upward motion (global $p<2\times10^{-5}$), so Sita is unmixed debris, a stream seen nearly end-on near
pericentre. It is distinct in its orbits from every catalogued group and stream, including its neighbours
DTG-67, Typhon, ED-4 and LMS-1, although the possibility of a common origin with some of them (Sect.~\ref{app:known}) %
is not excluded. Its $\alpha$-enhanced population at \feh$\approx-2.3$, older than $\sim12$\,Gyr and with a present stellar mass of at
least $\sim10^3$\Msun\ from star counts, points to a globular cluster or an ultra-faint dwarf.
The same neighbourhood holds Sita-outward, 55 stars moving outward and upward on similar orbits, very metal-poor but
$\approx0.4$\,dex more metal-rich than Sita even after removing field stars %
whether they are a second wrap of
the stream is left to future work (Sect.~\ref{app:outward}, Fig.~\ref{fig:outward}). High-resolution spectra of about ten members of each group would identify the progenitor and settle the link. Sita's orbit predicts where the rest of
the stream lies on the sky, which searches along known orbits, WEAVE and 4MOST surveys can test.

\begin{acknowledgements}
This work has made use of data from the European Space Agency (ESA) mission
\textit{Gaia} (\url{https://www.cosmos.esa.int/gaia}), processed by the \textit{Gaia}
Data Processing and Analysis Consortium (DPAC,
\url{https://www.cosmos.esa.int/web/gaia/dpac/consortium}). Funding for the DPAC
has been provided by national institutions, in particular the institutions
participating in the \textit{Gaia} Multilateral Agreement.
Guoshoujing Telescope (the Large Sky Area Multi-Object Fiber Spectroscopic Telescope, LAMOST) is a National Major
Scientific Project built by the Chinese Academy of Sciences. Funding for the project has been provided by the
National Development and Reform Commission. LAMOST is operated and managed by the National Astronomical
Observatories, Chinese Academy of Sciences.
Funding for the Sloan Digital Sky Survey IV has been provided by the Alfred P. Sloan Foundation, the U.S. Department
of Energy Office of Science, and the Participating Institutions. SDSS-IV acknowledges support and resources from the
Center for High Performance Computing at the University of Utah. The SDSS website is \url{https://www.sdss4.org}. SDSS-IV is
managed by the Astrophysical Research Consortium for the Participating Institutions of the SDSS Collaboration.
This work made use of the Third Data Release of the GALAH Survey \citep{Buder2021}. The GALAH Survey is based on data
acquired through the Australian Astronomical Observatory. We acknowledge the traditional owners of the land on which
the AAT stands, the Gamilaraay people, and pay our respects to elders past and present.
SF acknowledges support from the Centre national d'\'etudes spatiales (CNES) through a postdoctoral fellowship.
AS, ZY, NFM and RAI acknowledge funding from the European Research Council (ERC) under the European Union's Horizon 2020
research and innovation programme (grant agreement No. 834148). ZY is supported by the National Key R\&D Program of China via
2024YFA1611601. This work was supported by the Programme National Astro of CNRS/INSU with INP and IN2P3, co-funded by CEA and CNES.
\end{acknowledgements}

\section*{Data availability}
The 18 core-sample stars are listed in Table~\ref{tab:core}. The \textit{Gaia} DR4 source identifiers, positions, set (core sample or
extended member), astrometry, radial velocities, actions, orbital energies, peri- and apocentres and Pristine \feh\ of
all 65 Sita stars will be made available at the CDS. The LMS-1 member compilation used in Sect.~\ref{app:known}
is available from Zenodo (record 22312829).

\bibliographystyle{aa}
\bibliography{refs}

\begin{appendix}

\section{Isochrone likelihood}
\label{app:likelihood}

\paragraph{Likelihood.} For star $i$ with dust-corrected colour $c_i$ and absolute magnitude $M_i$, and an isochrone sampled densely at
points $(c_k, M_k)$, we take the nearest isochrone point in units of the uncertainties,
\begin{equation}
  \chi^2_i = \min_k \frac{z_{c}^2 - 2\rho_i z_{c} z_{M} + z_{M}^2}{1-\rho_i^2}, \quad
  z_{c}=\frac{c_i-c_k}{\sigma_{c,i}},\ z_{M}=\frac{M_i-M_k}{\sigma_{M,i}} ,
\end{equation}
and the star's likelihood
\begin{equation}
  \mathcal{L}_i = \frac{\exp(-\chi^2_i/2)}{2\pi\sigma_{c,i}\sigma_{M,i}\sqrt{1-\rho_i^2}} .
\end{equation}
The uncertainties are
\begin{align}
  \sigma_{c,i}^2 &= 2\times0.01^2 + (1.159\,\sigma_E)^2 + 0.03^2 , \\
  \sigma_{M,i}^2 &= 0.01^2 + (2.137\,\sigma_E)^2 + \left(\frac{5}{\ln 10}\frac{\sigma_\varpi}{\varpi}\right)^2 + 0.05^2 ,
\end{align}
where 0.01\,mag is the photometric uncertainty of each band, the second terms are the reddening uncertainties, the third the parallax uncertainty, and the
floors of 0.03\,mag in colour and 0.05\,mag in magnitude allow for the imperfections of the models themselves. Because an error in the dust correction
moves a star along the reddening vector, colour and magnitude uncertainties are correlated, $\rho_i=2.137\times1.159\,\sigma_E^2/(\sigma_{c,i}\sigma_{M,i})$.
To keep a single star off the sequence (a binary, a mismeasured star) from driving the fit, each star may instead belong to a uniform
outlier distribution $U$ over the plotted region, with a fraction $f$ marginalised over 0.01--0.60:
\begin{equation}
  \mathcal{L}(\mathrm{[M/H]},t) = \int \prod_i \bigl[(1-f)\,\mathcal{L}_i + f\,U\bigr]\,\mathrm{d}f .
\end{equation}

\section{The core-sample stars}

\label{app:core}

Table~\ref{tab:core} lists the 18 core-sample stars, the clustered stars that move inward and on which the properties of
Sita in Table~\ref{tab:props} and the isochrone fits rest, with their positions, distances, radial velocities, actions, peri- and
apocentres and Pristine-\textit{Gaia} \feh. It allows them to be followed up before the full table of the 65 Sita stars is
available at the CDS.

\begin{table*}
  \centering
  \caption{The 18 core-sample stars of Sita. Distances are the inverse of the zero-point-corrected parallax; $v_\mathrm{los}$ is the
  \textit{Gaia} DR4 radial velocity; actions and orbits are computed in the \citet{McMillan2017} potential
  ($J_\phi<0$\kpckms\ for disc rotation). \feh\ is the Pristine-\textit{Gaia} synthetic value with half its 16--84 per cent range,
  where reliable \citep{Martin2024}.}
  \label{tab:core}
  \small
  \begin{tabular}{lrrrrrrrrrc}
    \hline
    \textit{Gaia} DR4 source ID & RA & Dec & $d$ & $v_\mathrm{los}$ & $J_R$ & $J_\phi$ & $J_z$ & \rperi & \rapo & \feh \\
     & (deg) & (deg) & (kpc) & (\kms) & \multicolumn{3}{c}{(\kpckms)} & (kpc) & (kpc) & (dex) \\
    \hline
    552553937839959040 & 79.72 & 77.83 & 0.72 & $-$199.8 & 1068 & $-$215 & 2043 & 5.65 & 26.8 & -- \\
    1314928431223233152 & 252.94 & 34.47 & 1.26 & 108.5 & 1098 & $-$231 & 2063 & 5.71 & 27.3 & -- \\
    2469143820496965760 & 15.98 & $-$12.70 & 1.14 & $-$363.1 & 1078 & $-$57 & 2212 & 5.69 & 26.9 & $-2.56\pm0.14$ \\
    2482621256072699904 & 18.58 & $-$5.67 & 0.36 & $-$385.5 & 1087 & $-$27 & 2260 & 5.71 & 27.1 & -- \\
    2486128732524890368 & 34.51 & $-$8.89 & 5.37 & $-$285.7 & 994 & $-$174 & 2048 & 5.67 & 25.6 & -- \\
    2907057208529557632 & 81.36 & $-$27.72 & 1.41 & $-$94.1 & 1116 & $-$108 & 2195 & 5.76 & 27.6 & $-2.62\pm0.22$ \\
    3186056875327983360 & 69.85 & $-$8.49 & 0.57 & $-$219.8 & 1072 & $-$215 & 2071 & 5.74 & 27.0 & -- \\
    3196959735707919360 & 60.46 & $-$6.45 & 5.40 & $-$195.0 & 989 & $-$155 & 2059 & 5.60 & 25.6 & -- \\
    3284142142978043392 & 66.01 & 5.28 & 0.70 & $-$269.3 & 1060 & $-$172 & 2115 & 5.76 & 26.8 & -- \\
    3659706624643870336 & 211.01 & $-$0.41 & 0.74 & 380.8 & 1054 & $-$226 & 1986 & 5.50 & 26.3 & $-2.82\pm0.43$ \\
    3730191126780515456 & 195.15 & 6.57 & 1.46 & 353.2 & 1096 & $-$167 & 2175 & 5.87 & 27.6 & $-2.46\pm0.05$ \\
    4765410701908247296 & 89.77 & $-$58.30 & 1.29 & 33.9 & 1064 & $-$92 & 2136 & 5.56 & 26.5 & -- \\
    5110566780760680576 & 57.63 & $-$15.00 & 3.36 & $-$213.6 & 1004 & $-$208 & 2030 & 5.69 & 25.9 & $-1.92\pm0.07$ \\
    5151731735893011584 & 34.86 & $-$11.02 & 7.71 & $-$254.2 & 1045 & $-$231 & 2002 & 5.66 & 26.3 & $-2.30\pm0.13$ \\
    5594503732678118272 & 120.15 & $-$32.07 & 2.41 & 117.7 & 1061 & 111 & 2169 & 5.73 & 26.9 & -- \\
    5806792421244550656 & 241.93 & $-$71.35 & 0.16 & 230.7 & 1080 & 0 & 2259 & 5.63 & 26.9 & -- \\
    6139910870690285696 & 191.62 & $-$41.74 & 0.18 & 396.8 & 1286 & $-$88 & 2070 & 5.13 & 28.8 & -- \\
    6204147367941289984 & 225.17 & $-$33.78 & 2.97 & 276.0 & 997 & 97 & 2198 & 6.00 & 25.8 & $-1.84\pm0.08$ \\
    \hline
  \end{tabular}
\end{table*}

\end{appendix}

\end{document}